\documentclass[aps,prb,onecolumn,superscriptaddress]{revtex4-1}
\usepackage{amsmath}
\usepackage{graphics}
\usepackage{graphicx}
\usepackage{epsfig}
\usepackage{amssymb}
\usepackage{amsfonts}
\usepackage{color}
\usepackage{rotating}
\usepackage[T1]{fontenc}
 
\binoppenalty=\maxdimen
\relpenalty=\maxdimen

\begin{document}

\title{Characterization of superconducting grains with T$_c \sim$350K sorted by magnetic field separation: X-Rays diffraction, Raman and magnetic field effect.}

\author{Ana  \surname{Champi}}
\email{Corresponding author. E-mail: ana.champi@ufabc.edu.br}
\affiliation{Laboratory of New Carbon Materials: Graphene, Center of Natural and Human Sciences, Federal University of ABC, Santo André, SP 09210-580, Brazil}

\author{Manuel  \surname{N\'u\~nez-Regueiro}}
\email{Corresponding author. E-mail: manolo.nunez-regueiro@neel.cnrs.fr }
\affiliation{Univ. Grenoble Alpes, CNRS, Grenoble INP, Institut N\'eel, 38000 Grenoble, France}

\author{Thibaut \surname{Devillers}}
\affiliation{Univ. Grenoble Alpes, CNRS, Grenoble INP, Institut N\'eel, 38000 Grenoble, France}


\author{K.K.F.  \surname{Barbosa}}
\affiliation{Laboratory of New Carbon Materials: Graphene, Center of Natural and Human Sciences, Federal University of ABC, Santo André, SP 09210-580, Brazil}

\author{Fernando \surname{Sanchez}}
\affiliation{Laboratory of New Carbon Materials: Graphene, Center of Natural and Human Sciences, Federal University of ABC, Santo André, SP 09210-580, Brazil}

\author{Loris \surname{Roux-Balouzet}}
\affiliation{Univ. Grenoble Alpes, CNRS, Grenoble INP, Institut N\'eel, 38000 Grenoble, France}

\author{Tuan-Minh \surname{Nguyen}}
\affiliation{Univ. Grenoble Alpes, CNRS, Grenoble INP, Institut N\'eel, 38000 Grenoble, France}

\author{Pedro  \surname{Holland de Oliveira}}
\affiliation{Laboratory of New Carbon Materials: Graphene, Center of Natural and Human Sciences, Federal University of ABC, Santo André, SP 09210-580, Brazil}

\author{Thierry \surname{Crozes}}\affiliation{Univ. Grenoble Alpes, CNRS, Grenoble INP, Institut N\'eel, 38000 Grenoble, France}

\author{Eric \surname{Beaugnon}}
\affiliation{Univ. Grenoble Alpes, INSA Toulouse, University Toulouse Paul Sabatier, EMFL, CNRS, LNCMI, 38000 Grenoble, France}

\author{Fr\'ed\'eric \surname{Gay}}\affiliation{Univ. Grenoble Alpes, CNRS, Grenoble INP, Institut N\'eel, 38000 Grenoble, France}

\author{Didier \surname{Dufeu}}\affiliation{Univ. Grenoble Alpes, CNRS, Grenoble INP, Institut N\'eel, 38000 Grenoble, France}

\date{\today }

\begin{abstract}

It has been shown that magnetic separation sorts out high transition temperature  superconducting grains from different graphite powders.  Here we report characterization results on magnetically sorted particles from a brazilian natural graphite exceptionally rich in rhombohedral phase. Electrical resistance measurements show a transition at T$_{c}\sim$ 350K with a second transition at T$_c \sim$ 250K and zero resistance at $\sim$ 150K. Application of magnetic fields up to 9T show a clear effect on T$_c$ yielding a H$_{c2}\sim$90T for the 250K transition. Raman and X-rays diffraction analysis indicate a neat increase of the rhombohedral graphite phase, from 27 to 40\% in sorted grains. Our results would favor interpretations of superconductivity origin based on defects interfaces in rhombohedral graphite.  
\end{abstract}
\maketitle
\onecolumngrid

\section{Introduction}

Recently it has been reported that magnetic field separation processes sort out superconducting from normal grains in  solutions of graphite powders\cite{Nunez}. Superconducting transition temperatures as high as 600K have been obtained in some electrical resistance measurements. While the appearence of a Meissner effect have been observed in samples at about 450K\cite{Nunez}.
 
This observation supports claims that for many years have affirmed the existence of unidentified microscopic amounts of ferromagnetism and room temperature superconductivity in different types of graphite, i.e. highly oriented pyrolytic graphite (HOPG) and natural single crystals of AB (Bernal)  and ABC (rhombohedral)  \cite{EsquinaziGraf,EsquinWater,EsquinPersistent}. Its origin has been attributed to granular superconductivity in graphite interfaces\cite{Heikila}, with transition temperature presumedly to be above room temperature.

We must note that ferromagnetism\cite{Chen} and superconductivity\cite{Cao} have been observed in nano-devices made of a few layers of AA graphene twisted at a \textit{magic angle}. The generated Moir\'e patterns can be viewed as adatoms that generate extremely flat bands\cite{Mayou, MacDonald}. However, the superconducting transition temperatures for these systems are in the range of liquid helium.

On the other hand, superconducting transitions with several high temperature $T_c$'s, 110~K, 245~K, 320~K, have been reported in KC$_8$ deintercalated at room temperature\cite{Layek}. The low kinetics of such a transformation induces a bulk twisted graphite geometry leading to different twist angles and dopings. As mentioned above, only a small fraction of crystallites have the superconducting properties. Superconductivity in these compounds is thus granular, although almost percolation has been found for the transition at 245~K\cite{Raphael}.

Coming back to magnetic separation of room temperature superconducting grains\cite{Nunez}, it is highly encouraging for future developments that different graphites of synthetic, natural or spectroscopically pure origins yield similar results. However, the difficulty of such measurements, done on granular and non-homogeneous samples at high furnace range temperatures (> 500K) that hinder probing under magnetic field is an evident obstacle for reproductibility and study.

We report in this paper the magnetic separation done on a brazilian natural graphite powder exceptionally rich in rhombohedral phase. Fortunately, its grains yield a superconducting transition temperature just above room temperature, $\sim$ 350-370K, allowing the use of standard equipement, such as Quantum Design PPMS or MPMS3, that are limited to 400K.

We describe in this manuscript the separation technique and the characterization of basic superconducting properties, i.e. electrical resistance and magnetic properties of the concentrate of superconducting particles sorted from this particular brazilian natural graphite.

\section{Results}

\subsection{XRD  measurements}

\begin{figure}
	\centering
	\includegraphics[width=18cm]{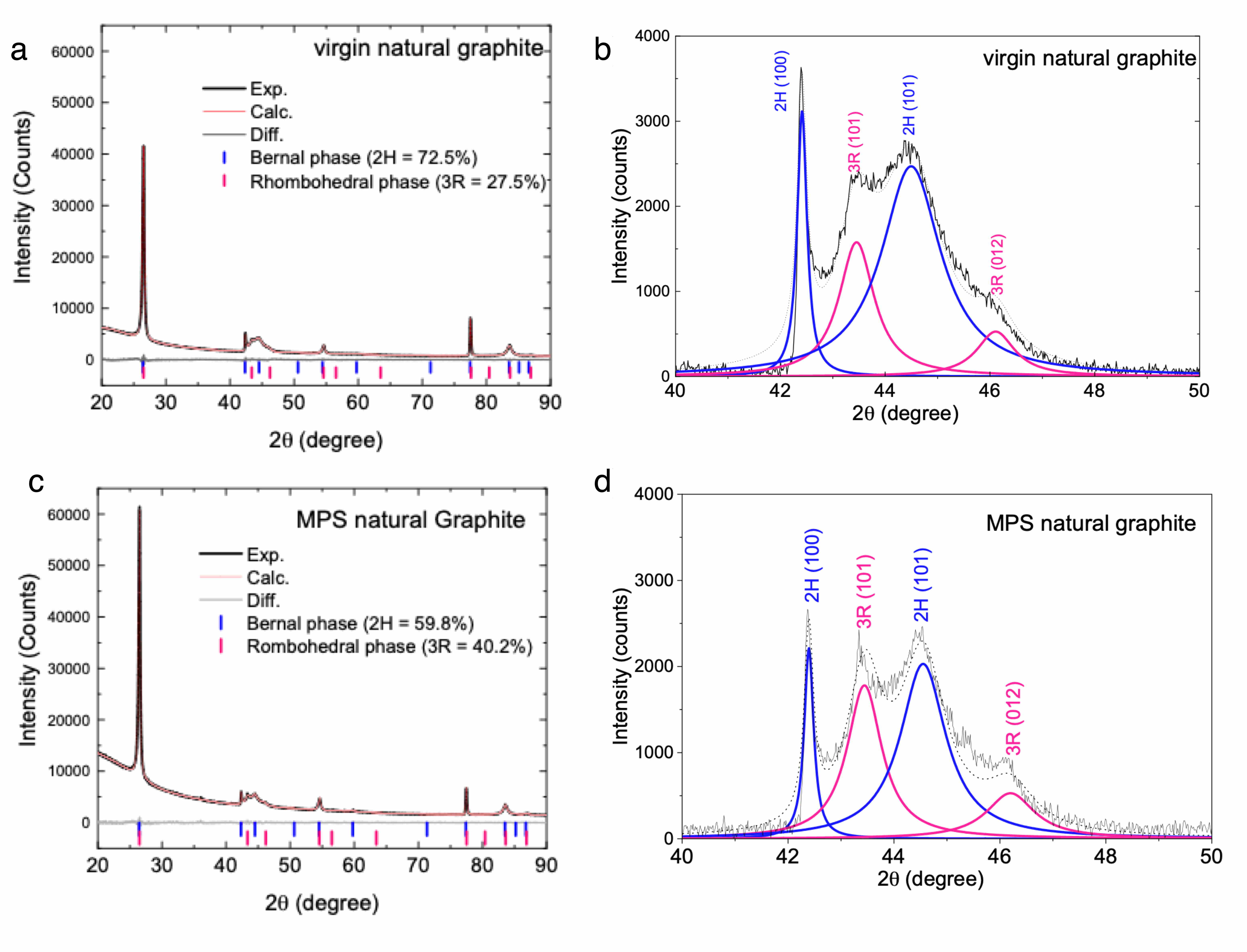}
	\caption{(a) and (b) Rietveld refinement of the X-ray diffraction pattern of the natural graphite and of the MDC sample. The black line represents the experimental pattern (Exp.), the red line the calculated pattern (Calc.), and the grey line the difference (Diff.) between them. Vertical tick marks indicate the peak positions of the hexagonal (blue) and rhombohedral (pink). In c) and d) the deconvolution of the lines of the a) and b) in both cases, the region 2$\theta$ =40$^{\circ}$ to 50$^{\circ}$ to determine the relative \% of 2H (101) and 3R(101). }
	\label{XRD}
\end{figure}

In Fig.~\ref{XRD}(b) and (c), the X-ray diffraction patterns and Rietveld refinement of the XRD pattern of an ultra-pure polycrystalline powder natural graphite before and after MDS samples confirming the coexistence of two crystalline phases of graphite hexagonal or Bernal (ABAB…) and rhombohedral (ABCABC…). The refinement yielded a 2H phase (space group P6$_{3/mmc})$with unit cell dimensions a = b = 2.456(77){\AA}  and c = 6.72(39){\AA} and a rhombohedral phase (space group R-3m) with unit cell dimensions a = b = 2.461(24){\AA} and c = 10.1439(42) {\AA}. The refinement achieved a satisfactory fit with $\chi^2$ = 1.87, which allowed obtaining the Miller indices (hkl) for the different 2$\theta$ as reported\cite{EsquinaziGraf}.

As we can see in Fig.~\ref{XRD}(a) and (c), the planes 002 (2H) and 003 (3R) are found in  2$\theta$ $\sim$ 26$^{\circ}$  which makes it difficult to separate the contributions of each phase. Therefore, as evident from figure 1c) and d) to the planes 101 (3R) and 101 (2H) are distinguishable in both samples to 2$\theta$ already 45$^{\circ}$. To resolve the lines and determine the integrated areas under each curve as a measure of their relative intensities, the software Magicplot 3.0.1 was employed using a Lorentz line-shape fitting approach. The ratio of the areas under these two lines can be used as relative percentages of the 2H and 3R phases in graphite\cite{Mohindar, Roldan}. Therefore, these ratios were calculated on the natural graphite and on the MDS samples separately, varying the ratio 2H/3R =  73/27 in the natural graphite to a ratio 2H/3R =  60/40 in the MDS.These values agree with those obtained by Rietveld refinement, as shown in Fig.~\ref{XRD}(a) and (c). On the other hand, using the Rietveld method to determine the contributions of 2H and 3R, we obtained very similar values, thus demonstrating the agreement between the two techniques.

Thus, we can observe that the percentage of 3R increases after MDC, which is interesting because the 3R phase is related to superconductivity at high temperatures\cite{Heikila}.

\subsection{Raman  measurements}

Raman spectroscopy is a powerful tool in the study of graphite-based materials providing important information such as deformations or defects in the region of $\sim$1350cm$^{-1}$ due to the appearance of the D band, the crystallinity of $sp^2$ bonds around 1580cm$^{-1}$ to the G band and the stacking of the Bernal ABAB...  or 2H and the rhombohedral ABCABC or 3R can be distinguished from the shape of the 2D band\cite{Pimenta,Fuinstra,Ramos} around 2715 cm$^{-1}$.

\begin{figure}
	\centering
	\includegraphics[width=15cm]{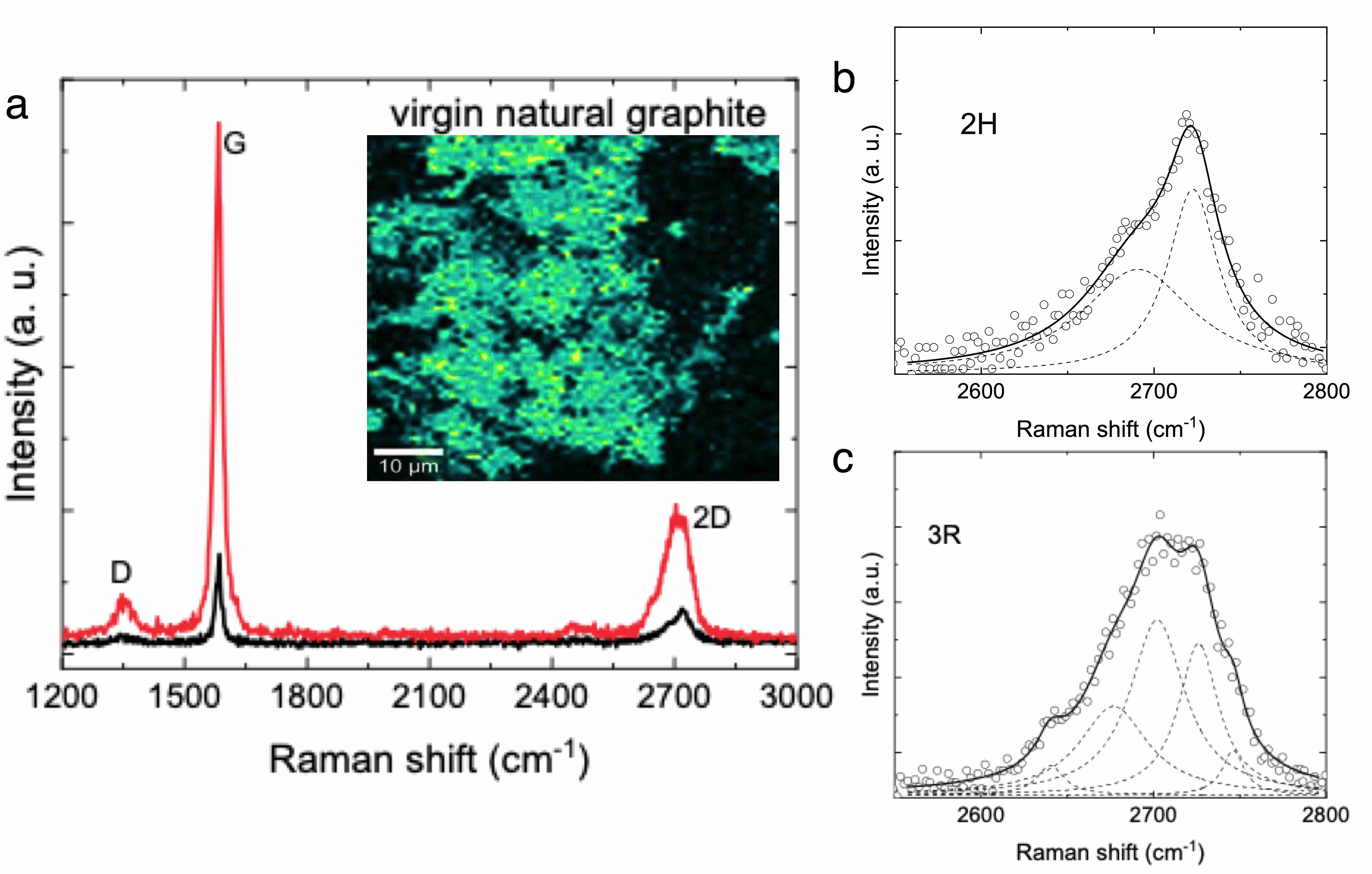}
	\caption{(a) Raman spectrum of the virgin natural graphite powder, in the inset is observed the mapping made on the selected area of the sample (in yellow colour the 3R and in green color the 2H regions). In b) the 2D band shows the stacking of the ABABA... and c) ABCABC... layers showing the deconvolution to 2H and 3R observed in the Raman mapping. }
	\label{Raman1}
\end{figure}

\begin{figure}
	\centering
	\includegraphics[width=17cm]{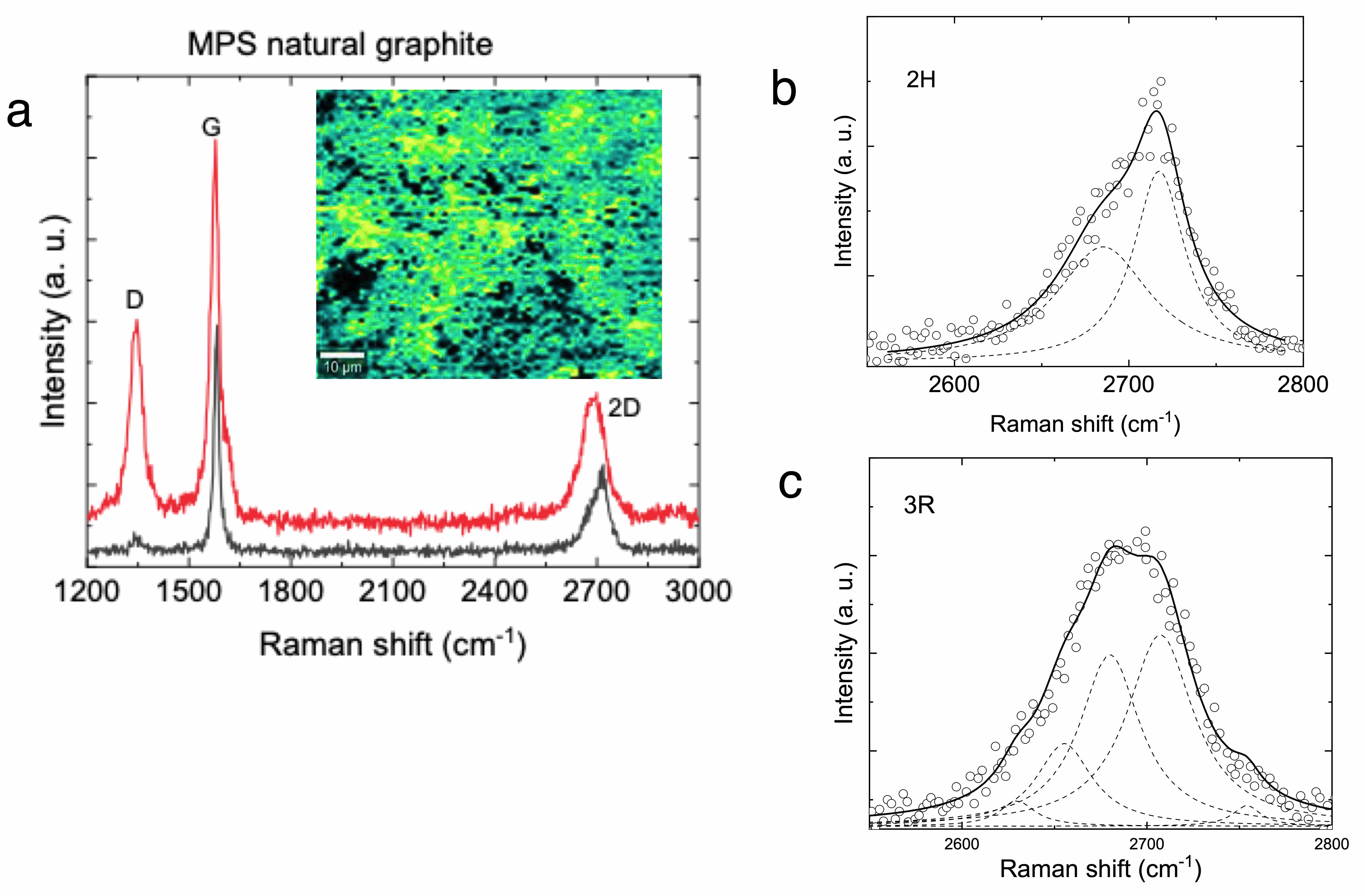}
	\caption{(a) Raman spectrum of the MPS natural graphite powder, in the inset is observed the mapping made on the selected area of the sample (in yellow colour the 3R and in green color the 2H regions). It is clear that the amount of yellow regions corresponding to 3R graphite has notably increased with respect to the non-separated graphite (Fig.~\ref{Raman1}a)(b) the 2D band shows the stacking of the ABABA... and c) ABCABC... layers showing the deconvolution to 2H and 3R observed in the Raman mapping. }
	\label{Raman2}
\end{figure}

In Fig.~\ref{Raman1}(a) and Fig.~\ref{Raman2}(a)  are shown the Raman spectra of the natural graphite before and after the SPM, in both cases the D, G and 2D bands are observed. The 2D bands for the 2H and 3R regions are well identified with their respective deconvolutions, Figures 2b,c and 3b,c. These 2D bands exhibit the characteristic Bernal and rhombohedral shape, in which we can observe the larger width of the 2D band of the 3R compared to the 2H. Therefore, a mapping of an area approximately 50$\mu$m$^2$ was performed in both samples, as shown in the inserts of the Fig.~\ref{Raman1}(a) and Fig.~\ref{Raman2}(a). To better appreciate these differences between the 2H and 3R regions, a colour scale from yellow to cyan shows the regions with the widest width of the 2D band to the smallest, thus indicating the yellow colour as the pure 3R regions and the cyan regions as pure 2H, while the green ones are a mixture of both. Since the laser penetration is around 1$\mu$m, we can consider by Raman spectroscopy a superficial study to the distribution of  2H and 3R phases. Thus, it is evident that after SPM on graphite the 3R regions show an increase, which agrees with the studies shown by XRD. However, this increase in 3R regions also seems to indicate an increase in structural defects due to the presence of the 2D band, which may be associated with the zigzag or armchair edges of the graphite powder grain boundaries after magnetic separation\cite{Gancado}. Thus, the increase in 3R phases may be associated, as well as defects due to grain boundaries, with a possible trapped current flow, which may contribute to the high T$_c$ observed\cite{Ana}.

\subsection{Electrical Resistance Measurements}

We have measured several samples yielding essentially the same results. The HC30 graphite was dissolved in water with tannic acid as a surfactant and then separated either with the decantation method or the vertical separator method \cite{Nunez}. A small drop ($<$1$\mu$l) was placed on the nanowire device described in Methods \cite{Nunez}. As the amount of tannic acid necessary to dissolve this highly hidrophobic graphite, the sample had to be cycled several times to 800K to eliminate it.

\begin{figure}
	\centering
	\includegraphics[width=13cm]{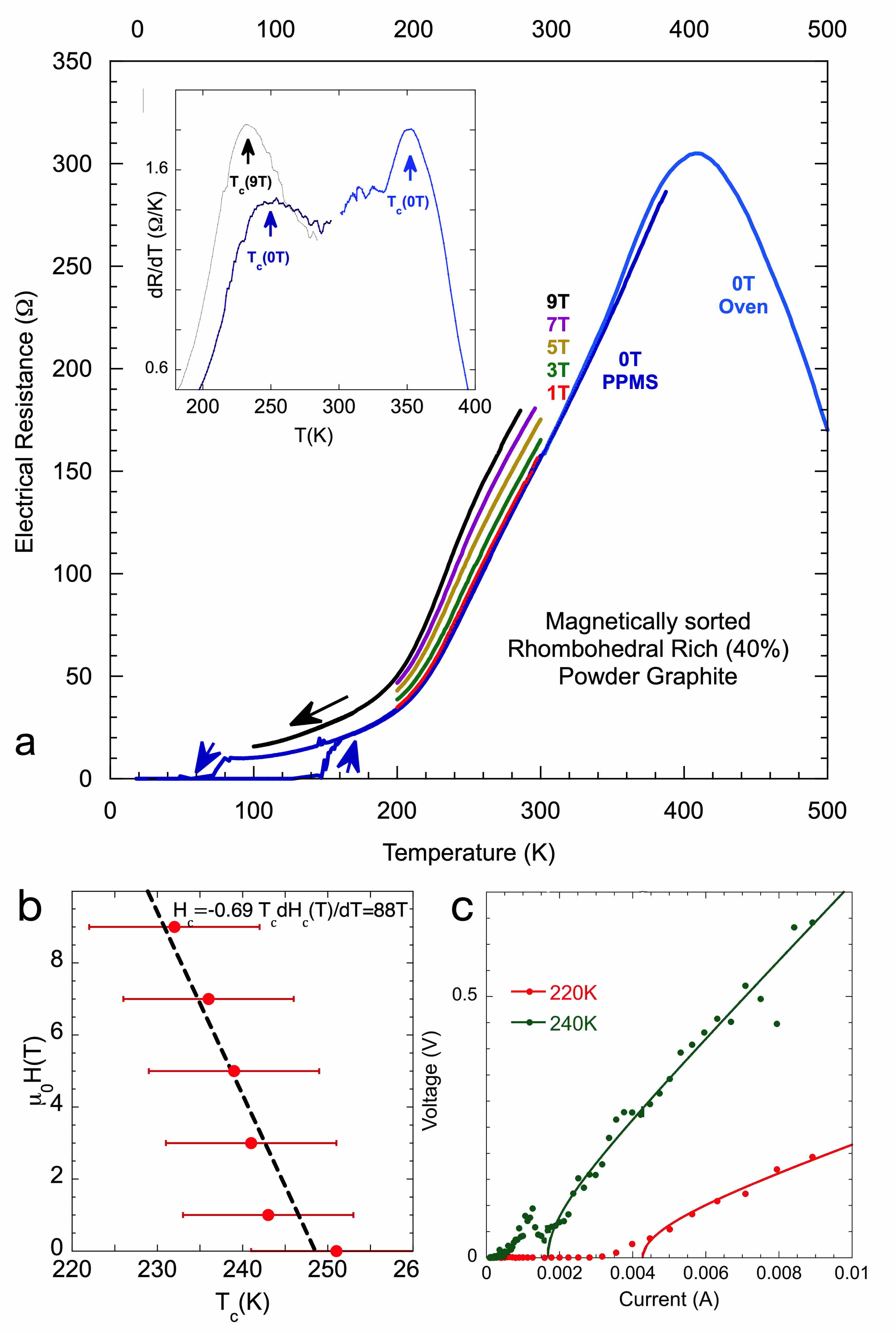}
	\caption{(a) The blue curve is the resistance of a magnetically sorted HC30 graphite sample. As measured in the oven, at high temperature we observe an activated behavior. At approximately 400K there is an onset to a superconducting transition, that has a medium T$_c$ ~350, as determined by the maximum of the derivative of the resistance versus temperature (insert, that coincides with the value obtained in magnetization measurements). The measurement in the PPMS shows a decrease with a shoulder describing a second superconducting temperature at $\sim$ 250K (Insert). Finally we observe an hysteretic jump to zero resistance around 100K. On application of a magnetic field the curves shift to lower temperatures (Insert). (b) The evolution of the T$_c$=250K with magnetic field, from whose slope we obtain an H$_{c2}\sim$90T. (c) Measurements of voltage as a function of current for another sample at two different temperatures.  At low currents we observe zero resistance that becomes finite above a critical current and then follows the behaviour expected for a Josephson junction eq.~\ref{IC} (solid lines; see text).}
	\label{Res1}
\end{figure}

We observe on Fig.~\ref{Res1}a at high temperatures the measurement in the oven. At high temperatures it has an activated behavior as observed for the virgin powder (insertFig.~\ref{Res2}). At 400K it shifts to a decreasing behavior that continues down to room temperature. We then show the measurement performed at the PPMS that continues the decrease slightly  flatening below 200K till it falls suddenly at $\sim$70K to zero and continues in this state down to 10K. On the way up it stays longer in the zero resistance state up to $\sim$140K, where it joins the descent curve. If we calculate the derivative of the resistance as a function of temperature, dR/dT, we observe two maxima (Fig.~\ref{Res1}b), one at $\sim$350K (from the oven data), and one at $\sim$250K with the PPMS data, implying that we have two different transition temperatures.

We have studied the behavior of this sample under magnetic field. The curves are shifted towards lower temperatures with a separation that is proportional to the applied magnetic field. To quantify this magnetic field effect, we have calculated dR/dT for different fields to determine the evolution of T$_c$, that we show on Fig.~\ref{Res1}b. From the obtained slope dH$_c$/dT$_c$ we calculate a critical field H$_{c2}$=88T for the 250K transition. We did not study the behavior of the jump to zero due to strong hysteresis irreversibilities. A similar behavior for a second sample is shown on Fig.~\ref{Res2} of Appendix I.

Finally we show on Fig.~\ref{Res1}c the behvior of voltage as a function of current for another sample only at two temperatures as the sample burnt at higher currents. At low currents we observe a zero resistance that becomes finite at a certain critical current $I_c$ (estimated $J_c\sim$ 2KA/cm$^2$ for the 220K measurement). Above this critical current both measuremnts follow the behavior expected\cite{Poole} for a Josephson junction represented by a parallel circuit 
consisting of a junction,  a capacitor C, and a conductance with G in the limit C $\sim$0

\begin{equation}
	{V=I_c.G[(I/I_c)^2-1]^{1/2}  }
	\label{IC}
\end{equation}

\subsection{Magnetization Measurements}

\begin{figure}
	\centering
	\includegraphics[width=16cm]{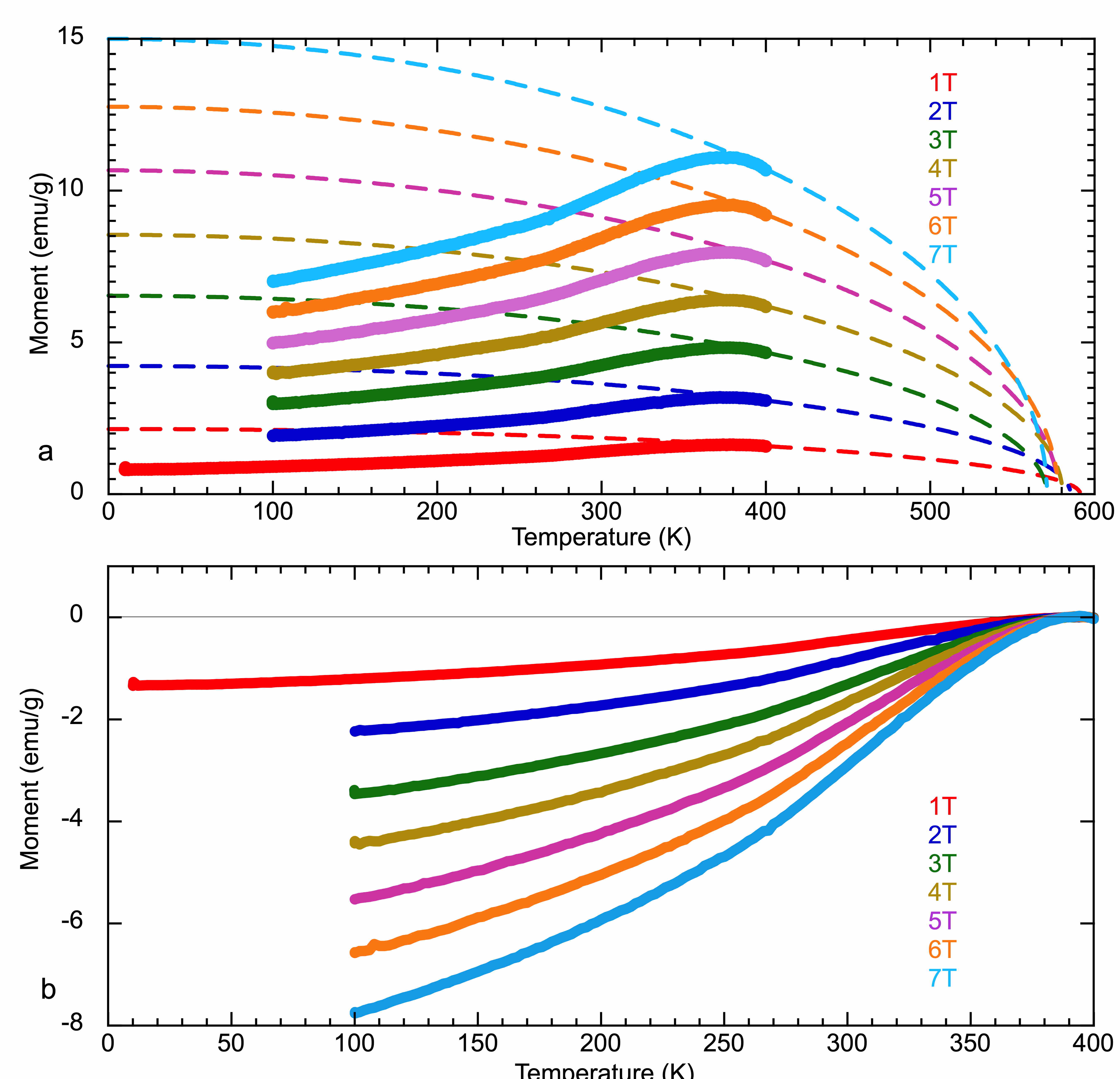}
	\caption{(a) Raw zero field cooled measurements of a sorted HC30 sample. We observe an increasing with temperature behavior that changes slope at about 350K. Assuming that we have a ferromagnetic contribution we fit each curve above 380K with expression (\ref{Ferro}). We obtain a T$_{Curie}=570\pm$10K. (b) Curves obtained after substraction of the each ferromagnetic fit. We observed that a diamagnetic state appears below 370$\pm$10K. 
	}
	\label{Magnetic}
\end{figure}

On Fig.~\ref{Magnetic}a we show zero field cooled (from 400K) magnetization measurements on a sorted HC30 graphite sample for different fields. We observe a rounded increasing behavior at high temperatures, that changes slope towards a gradual decrease with decreasing temperatures down to the lowest measured temperature. As has been done before\cite{Layek}, we fit expression (\ref{Ferro}) above 380K. For all fields it gives a \textit{T}$_{\mathrm{Curie}}$=570$\pm$20~K. 

\begin{equation}
{M_s(T,H)=M_0(H)[1-(T/T_0)^2]^{1/2}  }
\label{Ferro}
\end{equation} 

After substracting the obtained fits for each curve, we obtain the data plotted on Fig.~\ref{Magnetic}b. For all curves the dependence is what is expected for extended superconducting transitions, all with a T$_c\sim$370$\pm$20K, in agreement with the highest T$_c$=350K observed in the resistance measurements (Fig.~\ref{Res1}).

\section{Discussion}

We must stress that we report here that the magnetic separation process by decantation\cite{Nunez} was reproduced at the Federal University of ABC. Our separation method has allowed to increase the amount of superconducting grains in a brazilian graphite exceptionally rich in rhombohedral phase, although there is still a variable amount of non-superconducting graphite in our samples. One explanation is that in our solutions the superconducting particles attach to a certain amount of non-superconducting particles. Another possibility is that each sorted grain is only partially superconducting, as expected if the origin of this high temperature superconductivity is due to ABC-AB  interfaces or twisted layers. It is therefore difficult to estimate the percentage of superconducting particles. For the samples displaying zero resistance transitions, we observe percolation which according to the Landauer percolation criterion\cite{Landauer}  implies $\sim$ 30\% of superconducting grains. 

Concerning the determination of the magnetic critical field of our samples, we must remember that we are measuring a granular superconductor. The grains are connected by Josephson junctions, as suggested by Fig.~\ref{Res1}c. As our measurement is focused on the low temperature part of the curve, we actually determine the intergranular critical field, not the intragranular critical field, that can be orders of magnitude higher\cite{Clem}. Unfortunately, measuring the intragrain field would need measurements at higher temperatures. A guess for the intragranular value should be near to the determination performed in Ref. \cite{Layek} for the T$_c$=245K transtion in HOPG derived samples i.e. a thousand Tesla.

On the other hand, the fact that all of our samples display a ferromagnetism is intriguing. Tests done on purely ferromagnetic particle solutions in the vertical separator show  that the amount of ferromagnetic particles that accidentally pass into the upper channel due to non-laminar behavior is indeed negligeable, less than 1\%. This small value cannot explain the ferromagnetism that we measure in our samples that, from the start, have ferromagnetism as a very feeble impurity.  It would seem that, besides diamagnetic particles we have also concentrated ferromagnetic particles.

One possiblity is that many of our grains have superconductivity and ferromagnetism in different portions of the grain or coexisting, and that the balance of the magnetic forces is gained by the diamagnetism of the superconductor. The ferromagnetism may be from impurities or intrinsic. In fact, the proposed defects for the occurence of  high temperature superconductivity can be both superconductors or ferromagnets, depending on the particular doping of the defect. Thus, an inhomgeneous distribution on the grain with identical  stacking defect may be superconducting or ferromagentic if the doping distribution varies along the same grain.
Another possiblity is that that ferromagnetism coexists with superconductivity as in UCoGe\cite{Carley}, with a ferromagnetic state appearing well above superconductivity.

Our electrical resistance and magnetization measurements undoubtely point to a main superconducting state with a T$_c\sim$370K$\pm$20K. On the other hand, Raman and X-rays diffraction measurement indicate that the amount of rhombohedral phase almost duplicates on sorting, i.e. the material concentrated in superconducting grains has a larger amount of rhombohedral phase. 

Theoretically it has been proposed \cite{Volovik} and experimentally demonstrated \cite{Faugeras} that topological flat bands appear on the surface of rhombohedral graphite slabs. The symmetry near to the K and K$^\prime$ points generates a non trivial helicity with a winding number +/- 1, that at the surface passes to a winding number 0, generating one protected topological state that yields a single flat electronic band. Such a band should yield a very strong coupling superconductivity, candidate for a very high transition temperature. However, although thin rhombohedral stackings have shown superconductivity\cite{TcRhombo}, it is at a very low, $\sim$ 0.1K, transition temperature. 

Recently\cite{Weht}, it has been pointed out that, if the stacking order ABC of rhombohedral graphite is inversed at a stacking fault passing to CBA, the winding number will pass from +1 to -1, and hence two flat bands should be created at this inversion fault. These bands placed in the middle of the rhombohedral structure will also be topologically protected and, moreover, protected from external contamination. On the other hand, an ordered stacking of these faults naturally explains the stripes observed in transmission electron microscopy measurements\cite{Nunez} performed in crystals that render superconductivity with T$_c$$\sim$650K.

In conclusion, in this work we show the reproducibility of the simplest protocol for magnetically sorting room or above room temperature superconducting graphite grains. The procedure is feasible even for a high-school laboratory and our results should encourage other laboratories to try it. Besides, we also show that the amount of rhombohedral graphite doubles on magnetical separation. This focus the origin of room temperature superconductivity on the defects of rhombohedral graphite, although other defects such as twisted layers\cite{Cao} or domains\cite{Layek}, cannot be discarded.

\section{Material and Methods}{\textbf{Graphite sources}:
	We used brazilian natural graphite from Nacional do nGrafite(MG-Brazil) with grain size 10-30$\mu$m.

\textbf{XRD  measurements}:
Room-T powder X-ray diffraction (PXRD) data were collected on an STADI-P (STOE, Darmstadt, Germany) diffractometer operating in transmission mode to confirm the phase purity and/or the mass fractions of the different phases formed at each stage. studies were carried out to show the coexistence of well-ordered hexagonal and rhombohedral graphite in the investigated samples. The XRD measurements of the natural graphite samples and natural graphite separated magnetically samples were performed with monochromatic Cu K$\alpha$1 ($\lambda$ = 1.5406 $\AA$) radiation selected using a curved Ge (111) monochromator, operating at a tube voltage of 40KV and a I = 40mA. Data were recorded with a Mythen 1K (Detris, Baden, Switzerland) de 10$^{\circ}$ to 90$^{\circ}$ (2$\theta$), in step of 0.015$^{\circ}$, and a counting time of 100 s at each 1.05$^{\circ}$. Data have been analyzed using the Rietveld method implemented int the program\cite{Shin} TOPAS-Academic v.7 [1] and the crystal structures of the 2H and 3R polytypes were visualized using the VESTA software\cite{Momma} (Version 3.90.5a). And the analysis of the areas under the curve in the 40-50nm region of the 2$\theta$ using the MagicPlot 3.0.1 software.

\textbf{Raman measurements}:
	
Raman spectroscopic characterization was performed at room temperature (~295K) using a   WITec alpha 300R system equipped to acquire spectra with a $\lambda$ = 534nm from laser. The measure Raman spectra was obtained along with the samples as well as confocal hyperspectral Raman imaging by means of a piezoelectric stage accessory of the system.
A mapping of the samples was done between the internal voltage electrodes in an area around 50$\mu$m x50$\mu$m deposited by drop casting on silicon substrates. All acquisitions were performed using a grating of 1800 grooves mm$^{-1}$, 100x objectives (NA 0.9) and incident laser power of 2 mW.

	\textbf{Magnetic Decantation separation (MDS)}: Graphite powder is mixed with DI water (2~mg/mL), tannic acid and MnCl$_2$ (1~g/mL). Since graphite is hydrophobic, tannic acid is used as a defloculating agent, prohibiting the agglomeration of particles and slowing down considerably the sedimentation. The role of MnCl$_2$ is to turn water into a paramagnetic solution, and therefore increase the susceptibility contrast between graphite and the solution. The solution is introduced in a  spectrophotometric cell of dimensions 50x40x10~mm with a NdFeB magnet of dimensions 40x40x10~mm in contact with the sidewall of the cell with the direction of magnetization horizontal  and pointing to the cell.  The measured magnetic induction at the surface of the permanent magnet is $\sim$~0.5T. After being stirred, the liquid was  black and opaque. In the absence of the magnet, all particles fell to the bottom by gravity and the solution got clear . However, with the magnet a small amount of them stayed stuck to the wall opposite to the magnet . These particles that have supposedly the highest susceptibilities are then  extracted and cleaned from MnCl$_2$ compound using a dialysis cassette dilution process if the quantity was small or a high speed centrifuge with larger amounts. These separationss were performed at Sao Paulo.
	
	\textbf{Magnetic Vertically Sorting (MVS)}: is based on a microfluidic devices in which two micro-channels are put in contact on top of each other above a series of alternate up/down millimetric  permanent magnets. A suspension of graphite particles in deionized(DI) water with tannic acid is flowing through the bottom channel while  DI water is introduced in the upper channel. The particles with higher diamagnetic susceptibilities will be repelled further and migrate to the upper channel from which they can be extracted for analysis . This method appears to be more selective than the first one in the sense that the purity of the sorted particles is more important. These separations were performed at Grenoble.

	In the microfluidic separation method the suspension was prepared the day before and left decanting overnight to allow only the smallest grains to remain in suspension, $<$1$~\mu$m, with a final sorted mass ranging between 1mg and 0.1mg. 
	
	\textbf{High temperature resistivity measurements} were performed in home-made fast optical furnaces, in a four lead DC measurement with four tungsten elastic fingers to ensure the electric contact. Two different apparatus were used, one with four fixed  aligned contacts and the other with four fixed contacts in a van der Pauw configuration. We have measured the resistance using a Keithley 6220 precision current source and a Keithley  2182 nanovolt meter. Direct and reverse current are applied alternatively to remove offsets due to amplifiers and thermometric effect. Typically we inverted current ten times, waiting several seconds for current stabilization and performed an average. Th passage of current was monitored through a 1Kohm resistance, to avoid zero resistance caused by zzero current. The elliptical halogen lamp used for heating was controlled through TDK lambda power supply, and temperature measured with a thermocouple.
	
	Since  samples were made out of grains of very small size it was not so easy to place conveniently on the contacts. Their thin platelet shape together with the high conductance anisotropy of graphite renders zero resistance difficult to attain.  Four gold contacts supports were fabricated by electronic lithography with 100nm wide contacts, with a length of  2mm and separated by 150nm.  A water suspension of the sorted particles was deposited in the middle of the channels with a micro pipette. On drying, surface tension pushed the grains towards the contacts.
	
	It was necessary to anneal the sample at about 700~K or more to obtain a clear transition, probably to eliminate impurities such as tannic acid. Typically, we cycled five times at 10~K per minute increasing the current one order of magnitude in each cycle starting from 1nA. Unfortunately, the cycling to such high temperatures often finished by desegregating the sample before reaching a proper measurement.
	
	\textbf{Below room temperature resistivity measurements under magnetic field}
	
	Measurements below room temperature (up to 400K) were performed in a Quantum design PPMS using the furnished bridge that also monitors the passage of current. The magnetic field up to 9T was also provided by the PPMS.

	\textbf{Magnetization measurements} up to 400~K were performed in a Quantum Design MPMS3,VSM-Squid Magnetometer. The sample holders were thin plastic straws provided by Quantum Design. }

\textbf{Authorship contribution statement}
AC: Sample fabrication by separation, XRD and Raman measurements, Writing original draft, Management
MNR: Conceptualization, Sample fabrication by separation, Magnetization and electrical resistivity measurements and analysis, Methodology, Writing original draft, Management.
TD: Development of microfluidic devices for separation, sample fabrication.

HC: Spectroscopic measurements
LRB: Sample fabrication by separation
EB: Development .
TMN: Sample fabrication by separation
PHO: Sample fabrication by separation 
TC: Design and fabrication resistivity devices.

FG: Optical ovens for electrical resistivity
DD: Support magnetization.

\textbf{Acknowledgments}

 Ana Champi thanks to Nacional del Grafite-MG- Brazil for the graphite samples of high quality, to CEM at the Universidade Federal do ABC for the X-ray diffraction (PXRD),  CTNano-MG by Raman WITec alpha 300R  used for samples characterizations and for the financial support to “National Council for Scientific and Technological Development – CNPq, Process: 302584/2023-4, FAPESP Grant (2022/11894-1). We strongly acknowledge the firm steadfast support of our CNRS and University laboratories. 

\appendix
.

\section{Results}

\subsection{Electrical Resistance}

\begin{figure}
	\centering
	\includegraphics[width=16cm]{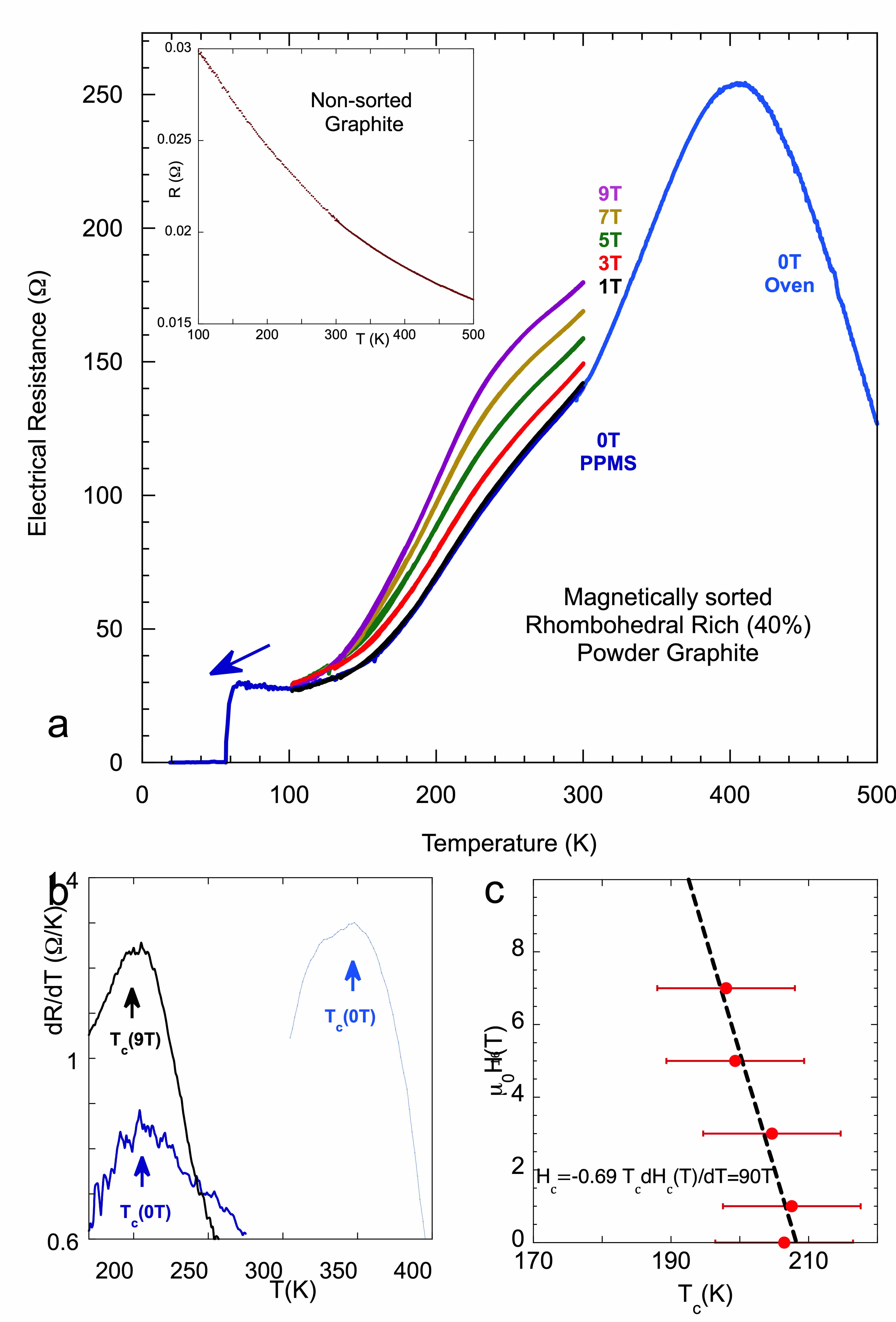}
	\caption{(a) On the insert we show the behavior of a non-sorted HC30 graphite sample, that follows an activated behavior down to 100K. The blue curve is the resistance of a magnetically sorted HC30 graphite sample. As measured in the oven, at high temperature we observe an activated behavior. At approximately 400K there is an onset to a superconducting transition, that has a medium T$_c$ ~350, as determined by the maximum of the derivative of the resistance versus temperature (Fig. (b), that coincides with the value obtained in magtnetization measurements). The measurement in the PPMS shows a decrease with a shoulder describing a second superconducting temperature at $\sim$ 210K (Fig.(b)). Finally we observe an hysteretic jump to zero resistance around 100K.On application of a magnetic field the curves shift to lower temperatures (Fig.(b)). On Fig. (c) we show the evolution of the T$_c$=210K with magnetic field, from which slope we obtain an H$_{c2}\sim$90T. }
	\label{Res2}
\end{figure}

We present an additional electrical resistivity measurement performed in  a sample sorted from HC30 in a vertical separator Fig.~(\ref{Res2}).

On the insert of Fig.~(\ref{Res2})a we show the behavior of a non-sorted HC30 graphite sample. It clearly that follows an activated behavior down to 100K, behavior that is expected in a mixture of graphite crystallites with random distribution. The perpendicular to the basal plane resistivity being activated and three orders of magnitude larger, it imposes its dependece over the metallic basal behvior. Any remaining excess of tannic acid surfactant will alos contribut re to this activated behavior . 

The blue curve of Fig.~(\ref{Res2})a is the resistance of a magnetically sorted HC30 graphite sample. As measured in the oven, at high temperature we observe an activated behavior. At approximately 400K there is an onset to a superconducting transition, that has a medium T$_c$$\sim$350, as determined by the maximum of the derivative of the resistance versus temperature (Fig. ~\ref{Res2}b), that coincides with the value obtained in magnetization measurements). The measurement in the PPMS shows a decrease with a shoulder describing a second superconducting temperature at $\sim$ 210K (Fig.~\ref{Res2}b). Finally we observe an hysteretic jump to zero resistance around 100K.On application of a magnetic field the curves shift to lower temperatures (Fig.~\ref{Res2}b). On Fig.~\ref{Res2}c we show the evolution of the T$_c$=210K with magnetic field, from which slope we obtain an H$_{c2}\sim$90T.

\bibliographystyle{aipnum4-1}

\newpage


\end{document}